\documentclass[12pt]{article}

\usepackage[utf8]{inputenc}
\usepackage{amsmath,latexsym,amssymb}
\usepackage{cite}
\usepackage{caption}
\usepackage{multirow}

\usepackage[colorlinks=true,citecolor=magenta,urlcolor=red]{hyperref}
\usepackage{hyperref}
\usepackage{color}
\definecolor{col_red}{rgb}{0.0,1.0,0.0}

\usepackage{graphicx}

\usepackage{geometry}
\newcommand{\be}{\begin{equation}}
\newcommand{\ee}{\end{equation}}
\newcommand{\bea}{\begin{eqnarray}}
\newcommand{\eea}{\end{eqnarray}}

\newcommand{\nn}{\nonumber}

\usepackage{subcaption}

\makeatletter
\@addtoreset{equation}{section}
\makeatother

\begin{document}

\begin{center}

  {\Large{\bf Physics Nobel Prize 2026:}} \vspace*{4mm} \\
  
  {\Large{\bf Using deep Antarctic ice to explore outer space}}
  \vspace*{8mm} \\

  {\normalsize  Alexis Aguilar-Arevalo and Wolfgang Bietenholz
    \vspace*{6mm} \\
  Instituto de Ciencias Nucleares \\
  Universidad Nacional Autónoma de México (UNAM) \\
 Apartado Postal 70-543, 04510 Ciudad de México, México}
 \vspace*{6mm} \\

\end{center}

The Nobel Prize in Physics 2026 was awarded to Francis Halzen
for his crucial role in masterminding the IceCube observatory
near the South Pole \cite{Nobel}. It uses about 1~km$^{3}$ of
Antarctic ice as its detector material to hunt for neutrino events.
Since the 1990s, Halzen planned this project and pushed it forward
until it was constructed in the period from 2004 to 2011, during the
Antarctic summers. A total of 86 bore-holes were used to instal
the optical sensors, extending up to a depth of 2450~m into the ice.

In 2013 IceCube reported strong evidence for the detection of
neutrinos of astrophysical origin, referring to 28 high-energy
events up to the PeV regime, {\it i.e.}\ with energies
up to O$(10^{15})~{\rm eV}$.
Such neutrinos reach us from astronomical distances, without being
deflected. Meanwhile IceCube has identified hundreds of high-energy
neutrino candidates, some of them can be associated with specific
astrophysical sources. They reveal direct and interesting
information about these sources.
Thus this block of Antarctic ice provides the basis for the
identification of powerful distant events in our galaxy and beyond.

\ \vspace*{12mm} 

\newpage

\tableofcontents

\section{What are neutrinos?}
\label{neutrinos}

\subsection{Neutrinos as elementary particles}
\label{elementary}

The material world is composed of
elementary particles. We know 25 types of them, which are
brilliantly described by the Standard Model of particle physics.
This includes 12 fermions (with spin 1/2), 12 gauge bosons
(the photon $\gamma$, the weak gauge bosons $W^{\pm}$, $Z^{0}$ and 8 gluons
for the strong interaction, all with spin 1) plus the Higgs particle,
which is a scalar (spin 0) and therefore also a boson.

The fermions are structured in three ``generations'' of leptons
and quarks:
\begin{center}
\begin{tabular}{|c|ccc|}
\hline
generation & 1 & 2 & 3 \\        
\hline
leptons & $\begin{array}{c} \nu_{e} \\ e \end{array}$ &
$ \begin{array}{c} \nu_{\mu} \\ \mu \end{array}$ &
$ \begin{array}{c} \nu_{\tau} \\ \tau \end{array}$ \\
\hline
quarks & $ \begin{array}{c} u \\ d \end{array} $ &
$ \begin{array}{c} c \\ s \end{array} $ &
$ \begin{array}{c} t \\ b \end{array} $ \\
\hline
\end{tabular}
\end{center}

The charges are equivalent for the different generations,
but the mass tends to increase for higher generations,
\be
m_{e} < m_{\mu} < m_{\tau} \ , \quad
m_{u} < m_{c} < m_{t} \ , \quad
m_{d} < m_{s} < m_{b} \ .
\ee

As the table shows, three of the lepton types are neutrinos, divided
in flavors which belong to one of the three fermion generations:
the electron-neutrino $\nu_{e}$, the muon-neutrino $\nu_{\mu}$
and the tau-neutrino $\nu_{\tau}$. Hence they are spin-1/2 fermions,
and they do not carry any electric charge, {\it nomen est omen}.
The known neutrinos are subject, however, to the weak interaction.
The neutrino masses will be discussed in Section \ref{neutrinomass}.

\subsection{Neutrino abundance throughout the Universe}
\label{abund}

Neutrinos are literally everywhere. A box of matches, anywhere
in the Universe, contains about 10,000 neutrinos of all flavors,
at any moment.

According to the established scenario, neutrinos decoupled
from other matter 2 seconds after the Big Bang, which gave rise
to the Cosmic Neutrino Background all over the Universe. It
has cooled down ever since, from an initial temperature around
$10^{10}~{\rm K}$ to its temperature today of $1.95~{\rm K}$.

This can be compared to the better known Cosmic Microwave
Background, which consists of photons. It decoupled later,
around 380,000 years after the Big Bang, its current
temperature is somewhat higher, $2.73~{\rm K}$, and its particle
number density is 1.2 times higher. Hence the neutrinos are the
second most abundant particles in our Universe.

Experimentalists are more interested in neutrinos of higher energy,
which can be detected. The Sun is a powerful source of
such neutrinos, which are generated by nuclear fusion
with energies up to about $19~{\rm MeV}$.
In essence, four protons and two electrons are converted
into a helium nucleus and two neutrinos,
\be \label{fusion}
4 p + 2 e \ \longrightarrow \ ^{4}{\rm He} + 2 \nu_{e}
+ \{ 26.731~{\rm MeV} \} \ .
\ee
The liberated energy constitutes most of the energy emitted by the Sun.  
This is so frequent that the Sun emits $1.8 \cdot 10^{38}$ neutrinos per
second. In most cases, they just pass through matter without any
scattering.
Their mean free path length in lead is about $10^{16}~{\rm m}$, close to
one light-year.
Every second, more than $10^{14}$ solar neutrinos pass through our body,
and we never notice. It is only thanks to their tremendous number that
neutrino detection has been successful at all (some people call it
``ghost hunting''). We will describe ways to
detect them in Sections \ref{detection} and \ref{IceCube}.

\subsection{Basic neutrino properties}
\label{properties}

Fermions have a left- or right-chirality, or handedness.
This is a fixed, internal property, like a left or a right glove.
One may wonder how this property
becomes manifest. If a fermion moves close to the speed of
light, then the chirality determines its polarization (almost
certainly): for a right-handed fermion, the spin points in the
direction of motion, and for a left-handed fermion in the
opposite direction.

The next question is how the spin is manifest. For an electrically
charge particle, like the electron, it is attached to a magnetic
moment, which can be aligned by a magnetic field. For the neutrino
we do not have this privilege, but in a transition, angular
momentum is conserved, and if a neutrino is involved, this holds
only if its spin is taken into account.

All neutrinos that have ever been detected, and that are described
by the Standard Model, are left-handed. We mentioned before that
they do not have electric charge, nor color charge, but they
do carry a weak charge, so they couple to the weak gauge bosons
$W^{\pm}$ and $Z^{0}$. This enables, for instance, the decay of $Z^{0}$
into a neutrino and its anti-neutrino (written with a bar),
\be  \label{Z0decay}
Z^{0} \ \to \ \nu_{e} + \bar \nu_{e} \quad {\rm or} \quad
\nu_{\mu} + \bar \nu_{\mu} \quad {\rm or} \quad
\nu_{\tau} + \bar \nu_{\tau} \ .
\ee
The leptons (anti-leptons) carry a lepton number $L=1$ ($L=-1$),
a quantity that has been conserved in all observations. In these
decays, even the generation-specific leptons numbers, $L_{e}$,
$L_{\mu}$ and $L_{\tau}$, are conserved, which only allows these three
neutrino decay channels. A precision study at the Large Electron
Positron Collider (LEP) at CERN strongly suggests that no additional
channel is missing, hence it is unlikely that more than three fermion
generations exist \cite{LEP}.

The mass term of a Dirac fermion is assembled by coupling its
left- and right-handed components. This is how the other leptons
(electron $e$, muon $\mu$ and tau $\tau$) as well as all the quarks
obtain their masses: both the left and right component couple to
the Higgs field. The Higgs field takes a non-zero vacuum expectation
value, which is proportional to the particle mass.
Neutrinos, on the other hand, were assumed
to be massless until the end of the 20th century. This seemed
consistent with the existence of only left-handed neutrinos.
In the 21st century this feature took another turn, which we will
comment on in Section \ref{neutrinomass}.

\section{Discovery of neutrinos}
\label{history}

\subsection{History}
\label{histo}

Since neutrinos are so extremely evasive, one might wonder
how they were ever discovered. It started with theoretical
arguments, put forward by Wolfgang Pauli in 1930. In contrast
to current habits is science, Pauli did not want to publish 
much, restricting himself to truly important work that
he was sure about. So this conjecture --- despite its importance
--- he only expressed in an informal letter. He did the same
with other groundbreaking ideas, such as the concept of
non-Abelian gauge theories.

At that time, people were puzzled about the $\beta$-decay.
From a modern perspective,\footnote{This was not yet known in 1930,
in particular the neutron was discovered only in
1932 \cite{Chadwick}.\label{neutron}} it transforms
a neutron ($n$) into a proton ($p$) plus an electron ($e$),
$n \ \rightarrow \ p + e$.
The mass difference $m_{n}-m_{p} = 1.3~{\rm MeV}$ provides
the electron mass $m_{e}=0.5~{\rm MeV}$ plus some kinetic
energy (which also depends on the nuclear environment).
So in the rest frame of the nucleons, this kinetic
electron energy should always be (practically) the same.
However, a broad electron energy spectrum was observed,
which ended around the expected endpoint.

Prominent physicists like Niels Bohr
considered being flexible about the principle of energy
conservation, but Pauli had a better idea: the decay emits
yet another particle, which must be electrically neutral
to conserve the charge
(that's why it had not been detected), and which carries away
part of the energy. It should be a spin-1/2 fermion, then
also angular momentum can be conserved.\footnote{Note that
the neutron and the proton are also spin-1/2 fermions,
although they are not elementary particles; they consist of
quarks and gluons.} Today we would add that it also needs
to conserve the lepton number of the first generation, $L_{e}$,
so the additional particle must be an anti-neutrino $\bar \nu_{e}$.
Thus the $\beta$-decay takes the form
\be
n \ \rightarrow \ p + e + \bar \nu_{e} \ .
\ee

The term ``neutrino'' was coined by Enrico Fermi in 1934, using the
Italian diminutive for this particle, which
he assumed to be massless \cite{Fermi}.\footnote{Fermi published his
paper in German, which was the dominant language in physics before
the 1930s. Since the term itself is Italian, the plural should actually
be ``neutrini'', but we adopt here the usual form ``neutrinos''.
Pauli wanted to call this particle a ``neutron'', but since 1932
this name was taken by a much heavier nucleon, cf.\ footnote
\ref{neutron}.}
Pauli had originally expected a mass similar to the electron;
today we know that they were both wrong, see below.

\begin{figure}
\begin{center}
\includegraphics[angle=0,width=.36\linewidth]{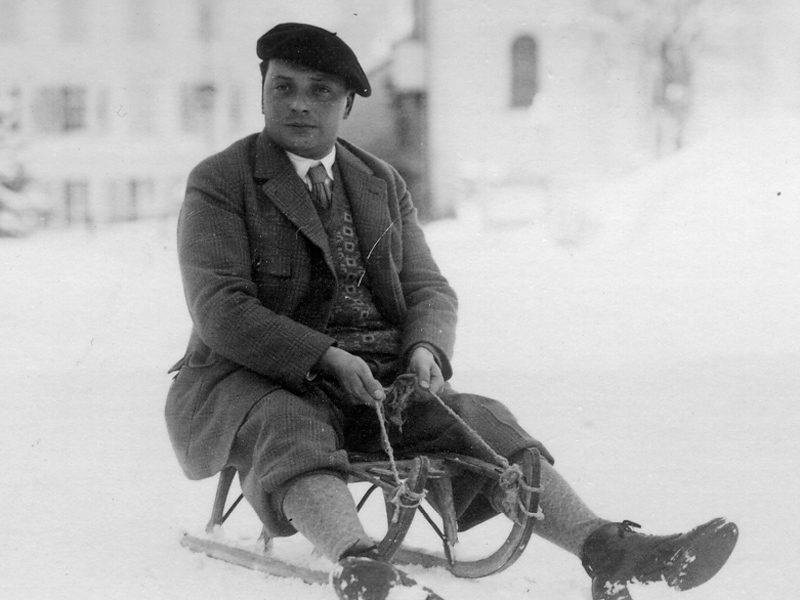}
\includegraphics[angle=0,width=.34\linewidth]{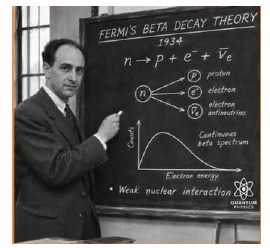}
\includegraphics[angle=0,width=.235\linewidth]{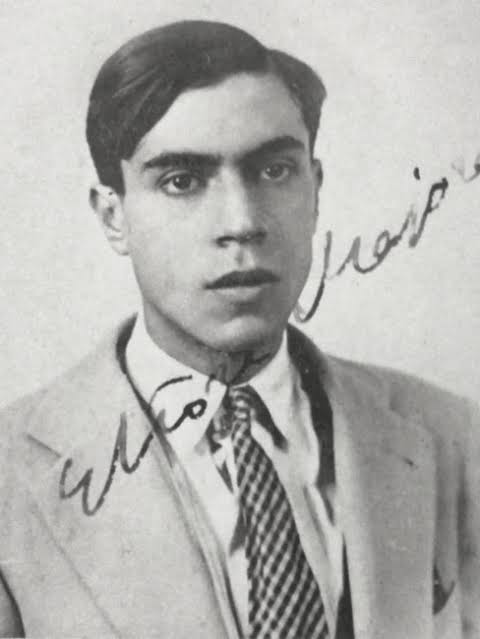}
\end{center}
\caption{\it{From left to right: Wolfgang Pauli (1900-1958),
Enrico Fermi (1901-1964) and Ettore Majorana (1906-1938 (?)),
three pioneers in the theory of neutrino physics. Majorana
mysteriously disappeared in 1938.}}
\vspace*{-3mm}
\end{figure} 

\begin{figure}
\vspace{-5mm}
\center
\scalebox{1.0}{\includegraphics{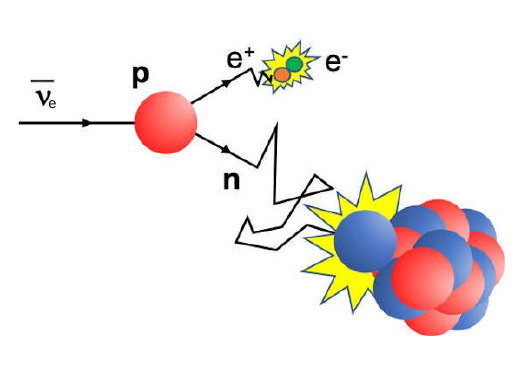}}
\vspace*{-4mm}
\caption{Illustration of the inverse $\beta$-decay in medium:
  the emitted positron is annihilated with an electron, and the
  neutron is captured by a nucleus.}
\label{figinvbeta}
\end{figure}

It took until 1956 for the neutrino to be detected. Clyde Cowan and
Frederick Reines led an experiment with two tanks,
each one with 200 liters of water with dissolved cadmium chloride
(CdCl$_{2}$). They were hunting for anti-neutrinos emitted by a nuclear
reactor in South Carolina \cite{ReinesCowan}.\footnote{This project
emerged after they gave up their original idea to detect neutrinos
from a nuclear test explosion above ground.} 
They monitored the water, very close to the reactor but 12~m under
ground to shield it from the background of cosmic radiation.
Indeed, their experiment revealed some events of an inverse $\beta$-decay,
\be  \label{invbeta}
p + \bar \nu_{e} \to n + e^{+} \ .
\ee
The positron $e^{+}$ was detected when it annihilated somewhere
with an electron, and the neutron was captured by a cadmium nucleus,
which led to a photon emission.
This is illustrated in Figure \ref{figinvbeta}.
This simultaneous detection was clear evidence for an inverse
$\beta$-decay.

Cowan and Reines sent a telegram to Pauli to inform him that the
particle that he had hypothesized actually exists.
Pauli had been skeptical about the feasibility of a neutrino
detection, and he had bet a case of champaign that this won't
succeed, at least not during his lifetime.
After receiving this telegram while he was at CERN, Pauli
did celebrate with colleagues over champaign.

As in many other cases, it took a long time, until 1995,
for this discovery to be honored with the Nobel
Prize for Reines (Cowan had died in 1974).
Pauli's role would have been difficult to take into
account, because his proposal had not been properly published.
Anyhow, he passed away already in 1957, and in 1945 he had been awarded
the Nobel Prize for another achievement, the famous Exclusion Principle
for fermions.

In a strange chronology, the 1988 Nobel Prize in physics was already
awarded to Leon Lederman, Melvin Schwartz and Jack Steinberger for the
discovery of an additional neutrino. It was the $\nu_{\mu}$, which had
been observed back in 1962 in the charged pion decays \cite{numu}
\be
\pi^{+} \to \mu^{+} + \nu_{\mu} \ , \quad 
\pi^{-} \to \mu + \bar \nu_{\mu} \ .
\ee
As in the $Z^{0}$-decays (\ref{Z0decay}),
even the generation-specific lepton number is conserved
in these decays, hence the emerging neutrino (or anti-neutrino)
must be different from $\nu_{e}$ (or $\bar \nu_{e}$).

Finally, in the year 2000 the DONUT Collaboration at Fermilab
discovered also the neutrino $\nu_{\tau}$ \cite{nutau}, which did,
however, not lead to a Nobel Prize. That particle was highly expected,
because the Standard Model is theoretically consistent only with
complete fermion generations (though the number of generations is
not predicted). The $\nu_{\tau}$ was the last missing fermion
in the table of Section \ref{elementary}.

\subsection{Neutrino oscillation}
\label{osci}

Another Nobel Prize for neutrino physics was awarded in 2015.
It honored the observation of neutrino oscillation,
which means that neutrinos change their flavors, even without
interacting. This was demonstrated by the observatories
Super-Kamiokande in the Kamioka mine in Japan, in 1998
\cite{Super}, and the Sudbury Neutrino Observatory
(SNO) in Ontario, Canada, in 2001 \cite{SNO}.
We have reviewed it extensively at that time \cite{AAAWB}.

The first observatory to provide compelling evidence
for $\nu$-oscillation was Super-Kamiokande, monitoring
50,000 tons of water about 1000 m underground. It detected atmospheric
neutrinos, which are generated when powerful cosmic rays hit the
terrestrial atmosphere, causing an ``air shower'' of secondary
particles. Their flux is well-known, and
it was confirmed for $\nu_{e}$ and $\bar \nu_{e}$.

However, part of the expected $\nu_{\mu}$ and $\bar \nu_{\mu}$
flux was missing, and it was further suppressed for neutrinos
which first have to pass through the Earth (although the
Earth hardly shields any neutrinos). The explanation was that
part of these $\nu_{\mu}$ were converted into
$\nu_{\tau}$, which Super-Kamiokande could not detect. This
transition takes a while, so it is more likely for neutrinos
travelling across the Earth.

The picture was completed by the SNO,
which is even 2000~m under ground. It focused on solar neutrinos,
and it used heavy water, D$_{2}$O, as its detection material.
This allowed SNO to measure separately the flux of solar
neutrinos of all flavors, and the $\nu_{e}$-flux only.
The former matched the predicted solar neutrinos production,
but the $\nu_{e}$-flux is just one third of it. Since the nuclear
fusion (\ref{fusion}) generates solely $\nu_{e}$, the
explanation is that on the way to Earth the flavors change
such that all three flavors become equally frequent. Actually
the equilibration already happens inside the Sun \cite{msw}.

This observation finally solved the long-standing
Solar Neutrino Puzzle, {\it i.e.}\ the question:
why is only 1/3 of the expected $\nu_{e}$-flux observed?
This question puzzled the community since the late 1960,
when the solar $\nu_{e}$-flux was observed in the Homestake
gold mine in South Dakota \cite{Homestake}. In 2002 Raymond Davis
was awarded a Nobel Prize for the detection of solar neutrinos.

His prize was shared with two persons, one was Masatoshi Koshiba,
a pioneer of the Kamiokande experiment, the predecessor of
Super-Kamiokande. It confirmed the solar neutrino flux, and it
even detected 11 neutrinos from the supernova SN 1987A \cite{SN87}.
This was the nearest supernova since the one observed by Kepler in
1604: it occurred in the Large Magellanic Cloud, at a distance of
168,000 light-years, and it was visible by eye.

\subsection{Neutrino masses}
\label{neutrinomass}

We anticipated in Subsections \ref{properties} and \ref{histo}
that in the 20th century neutrinos were assumed to
be massless, as Fermi had conjectured \cite{Fermi}.
This corresponds to the traditional form of the Standard Model,
and it is consistent, because a fermion mass is usually obtained
by the coupling of a left- and a right-handed component, and with
zero mass no right-handed neutrino is needed (cf.\ Section
\ref{properties}).

Now that the oscillation of freely moving neutrinos
$\nu_{e}$, $\nu_{\mu}$ and $\nu_{\tau}$ has been demonstrated, however,
different neutrino masses are needed for an explanation.
They occur in three different mass eigenstates, $\nu_{1}$,
$\nu_{2}$, $\nu_{3}$. The masses drive their time evolution, but
these eigenstates do not coincide with the flavor eigenstates.

Let us simplify the picture to only two neutrino flavors,
$\nu_{a}$ and $\nu_{b}$, which differ from the two mass eigenstates
$\nu_{1}$ and $\nu_{2}$. The transition rate
$\nu_{a} \leftrightarrow \nu_{b}$ depends on the squared mass
differences,
\be
\Delta m^{2} = |m_{1}^{2} - m_{2}^{2} | \ .
\ee
The larger $\Delta m^{2}$, the faster the oscillation,
while there is no oscillation for $\Delta m^{2} = 0$.
Returning to three generations, this implies that the
neutrino masses are non-zero (or, to be pedantic, at least
two of the three masses must be non-zero).

The attempts to measure these masses have not been successful
so far, but the corresponding experiments could establish upper bounds.
The direct experimental observations can only refer
to the neutrino flavors, which determine their weak interaction.
Although they are no mass eigenstates, the following bounds are
experimentally established \cite{PDG},
\be
m_{\nu_{e}} < 0.45~{\rm eV} \ , \quad
m_{\nu_{\mu}} < 0.19~{\rm MeV} \ , \quad
m_{\nu_{\tau}} < 18.2 ~{\rm MeV} \ .
\ee
Further bounds are derived from cosmological arguments,
but they depend on certain assumptions.

This suggests that right-handed neutrinos exist as well
(although this conclusion is not compelling, see {\it e.g.}\
Ref.\ \cite{book}): they would be free of any charges, {\it i.e.}\
``sterile'', so they would not couple to any gauge field of the
Standard Model.
They give rise to the Majorana neutrinos, which are their own
anti-particle (it they exists), just like the photon.
This is only possible for a sterile particle, since a particle
and its anti-particle have opposite signs for all charges.

Majorana neutrinos are usually assumed to be very heavy.
Since their mass does not depend on the Higgs mechanism, it seems
obvious to estimate it in the magnitude of another natural
scales at hand, in particular the Planck scale of $10^{28}~{\rm eV}$,
or perhaps the Grand Unification scale around $10^{25}~{\rm eV}$.
That could explain why the left-handed neutrinos are very light
(``seesaw mechanism'' \cite{Mink}), and it makes it even more
plausible that Majorana neutrinos have never been detected.
This an exciting field of research, but this article
focuses on the known, left-handed neutrinos.

\subsection{Rise and fall of superluminal neutrinos}

Let us also recall the tragic episode that lasted from September
2011 to February/March 2012. The  experiment OPERA in the
Gran Sasso Laboratory in Italy measured $\nu_{\mu}$
neutrinos coming from CERN, which travelled over a distance of
730~km. Based on 15,000 events they observed that these neutrinos
moved faster than the speed of light in vacuum; they were claimed to
have arrived some 60~ns too early \cite{OPERA}. The physics community
was shocked and remained skeptical, even part of the OPERA
collaboration preferred not to sign the preprint.
The physical framework of relativity is so tightly bound
that this was really hard to believe, but other people insisted
that physics is an empirical science, so experimental observation
ultimately matters.

It attracted considerable attention:
within half a year, until March 2012, this preprint
was cited 265 times according to the data base INSPIRE,
with numerous rather exotic attempts of an explanation.

Then the game was over: OPERA  found problems in its delicate timing
system, related to a faulty fiber-optic connection and the timing
oscillator. After the correction, the measured neutrino speed was
compatible with the speed of light (the tiny delay due to the neutrino
mass is not detectable). The article got finally published in October
2012 \cite{OPERA}, in its corrected form.

So the superluminal neutrinos joined the list of spectacular
announcements, which turned out to be wrong. Other examples are
the cold fusion in 1989, or the diphoton event excess at 750~GeV,
which was announced in 2015. It seemed to suggest a new particle,
until this excess disappeared with more statistics. In light of
such occurrences, one might appreciate that Nobel Prizes are not
handed out too quickly, although we are often confronted with
the opposite extreme.

\section{Methods to detect extremely evasive particles}
\label{detection}

The preferred way to detect neutrinos makes use
of their Charged-Current (CC) interactions, by means of which
a neutrino of a definite flavor, $\nu_e$, $\nu_\mu$ or $\nu_\tau$,
can transform into its corresponding electrically charged
lepton $e$, $\mu$ or $\tau$. This happens
through the exchange of a $W$-boson with a target particle,
typically an atomic electron or a proton or neutron inside
an atomic nucleus. The outgoing charged lepton, together
with any other particles produced in the interaction, must deposit
sufficient energy in the detector to generate a visible signal.

In this way, a typical neutrino detector works by noticing the
sudden appearance, above a given energy threshold, of a charged lepton,
and possibly other particles, inside its sensitive volume,
without any signal that another particle (typically charged)
entered this sensitive volume from the outside.
The type of lepton produced indicates
the flavor of the incoming neutrino. In some cases, the reconstructed
directions and energies of the outgoing particles can be used
to infer the direction and energy of the incoming neutrino.

Flavor-blind Neutral-Current (NC) interactions, where the
neutrino scatters off a target particle, via the exchange
of a $Z^0$-boson, are used when the energy deposited
in the interaction can be readily measured.
The $Z^0$-decay may follow one of the three options given in
relation (\ref{Z0decay}).

The probability of neutrino interactions, or the neutrino
cross-sections, are famously small, cf.\ Section~\ref{abund}.
Therefore, to achieve a
sufficient number of events, experiments often require some
combination of a large flux, a large detector mass, and long
running time. Neutrino cross-sections increase with the
neutrino energy; in fact, normal matter can become opaque
to neutrinos of very high energies.

Neutrino detectors are typically placed under some amount
of overburden in order to reduce the incidence of cosmic
ray muons and other cosmogenic particles that can generate
an unwanted background. The necessary amount of overburden
depends on the intensity of the neutrino source and the detectors
capacity to distinguish neutrino interactions from the background.

Neutrino detectors are typically constructed with very
pure materials to reduce as much as possible activity
from inherent radioactive decays; too much radioactivity
could bury an otherwise clear neutrino signal.
    
\subsection{Detection of neutrinos with very low energies}

The lowest energy neutrinos we know about are those comprising
the Cosmic Neutrino Background (C$\nu$B) mentioned before in
Section \ref{abund}.
Despite there being a comparable amount of these neutrinos as
there are photons from the Cosmic Microwave Background
throughout the Universe, due to their tiny
energy, estimated to be between $10^{-4}$ to $10^{-6}$~eV, and mass,
they are particularly challenging to detect.

One promising method that has been proposed is the threshold-free
reaction of neutrino capture in $\beta$-decaying nuclei sought
after by the PTOLEMY experiment \cite{ptolemy},
\be
\nu_e + ^3_{1}\!{\rm H} \ \rightarrow \ ^3_{2}{\rm He} + e \ ,
\ee
where tritium ($^3$He) is the isotope of choice due to its
lifetime, availability, and its relatively high cross-section
for neutrino capture at low momentum.
The electron emitted in this
neutrino capture possesses an energy slightly higher that
the endpoint of the natural $\beta$-decay spectrum. Therefore the
signal is a tiny spike in the electron spectrum,
located at an energy higher than
the usual endpoint by twice the value of the neutrino mass.
Observing this effect will require
a spectrometer with sub-meV resolution measuring electrons from
a macroscopic tritium source at a significantly lower rate, which
poses an experimental challenge. PTOLEMY plans to use
about 100~g of tritium on a mono-layer of graphene substrate to
limit energy smearing and energy loss due to transit through the
material.

Other ideas have been proposed, for example the search for
spectral distortions of ultra-high energy particles reaching the
Earth after interacting with the C$\nu$B, or effects of the C$\nu$B
on the energy levels of atomic electrons
(Stodolsky effect \cite{stodolsky}).
Although possible in principle, these remain out of reach so far.

There is, however, clear indirect evidence of the existence of
the C$\nu$B. Its presence can be inferred
from precise measurements of the temperature fluctuations of
the Cosmic Microwave Background across the sky (1 part in 10,000)
carried out by space probes such as the Planck satellite
\cite{planck}.  Allowing for the contribution to the Universe's
energy density in radiation at early times from a relativistic,
radiation-like species, the data show that there is only room
for a species which comes in three types: the three flavors of
neutrinos of the Standard Model, which are displayed in the
table of Section \ref{elementary}.

Moving up in energy, neutrinos in the range from 100~meV to 1~keV,
produced in the early Universe and later
by thermal processes in stars, are similarly difficult to detect.

\subsection{Detection of neutrinos with low to intermediate energies}

The inverse $\beta$-decay (\ref{invbeta}), used by Reines and Cowan
and illustrated in Figure \ref{figinvbeta},
is still today the channel of choice to observe reactor
anti-neutrinos $\bar{\nu}_e$. Nuclear reactors
produce roughly $2\times 10^{20}$ $\bar \nu_e$ per second
per GW of thermal power. At distances of tens of meters from the
core of a typical commercial reactor, the fluxes are of order
$10^{12}$ to $10^{13}$~cm$^{-2}$s$^{-1}$.  Given the tiny neutrino
cross-section, massive detectors, in the magnitude of tons to ktons,
depending on the reactor-detector distance, are required to achieve
a practical detection rate. Typical reactor anti-neutrino detectors
use liquid scintillators\footnote{A scintillator is a material
that absorbs the energy of incoming high-energy radiation or particles
and emits that energy as a brief flash of visible or ultraviolet light.}
doped with a material with a large
neutron capture cross-section,  instrumented with photo-multiplier
tubes (PMTs). The PMTs detect the prompt light from the relativistic
positron scattering off the scintillator molecules and its eventual
annihilation, followed by the delayed signal (of order 10 to 100 of
microseconds) from the capture of the neutron. Modern detectors
use Gadolinium (Gd) doped scintillators, since Gd has the largest
neutron capture cross-section of all stable elements. The experiments
Daya Bay \cite{dayabay}, Reno \cite{reno}, and Double-Chooz
\cite{doublechooz} all used this technique for precision
measurements of the oscillations $\bar \nu_e \leftrightarrow \bar \nu_{\mu}$
and $\bar \nu_e \leftrightarrow \bar \nu_{\tau}$ of anti-neutrinos
of a nuclear reactor over distances up to 1.6~km.

The inverse $\beta$-decay (\ref{invbeta}) was also used by the KamLAND
experiment \cite{kamland} to detect the neutrinos from all 54
reactors in Japan, prior to the Fukushima disaster
in 2011.\footnote{This disaster prompted Japan to shutdown all
of its nuclear power plants, policy which is now being reversed.}
KamLAND used a 13 m diameter nylon balloon filled with 1~kton of
liquid scintillator at the location of the original Kamiokande
detector in the Kamioka mine.
It was also the first to detect geo-neutrinos: these are $\bar \nu_{e}$
generated in the radioactive decay chains of $^{238}$U and $^{232}$Th
inside the Earth.

Solar neutrinos $\nu_e$ reach the Earth with a
flux of roughly $6.5 \cdot 10^{10}$~cm$^{-2}$s$^{-1}$ with a broad
range of energies from about 0.1 to 19~MeV. To detect them,
Raymond Davis (whom we mentioned before)
used a radiochemical detection technique, filling a large
underground tank at a depth of 1478 m, with 613 tons of
perchloroethilene, which is commonly used as dry-cleaning
fluid. The neutrinos were detected through their capture in the
stable isotope of chlorine $^{37}{\rm Cl}$ via the transition 
\be
\nu_{e} + ^{37}_{17}{\rm Cl} \ \rightarrow \ ^{37}_{18}{\rm Ar} + e \ .
\ee
This reaction has a threshold of 813 keV, which was too high to
detect the largest component of the solar neutrino flux. The
interaction produced the unstable isotope of argon, $^{37}_{18}{\rm Ar}$,
which decays by electron capture with a half-life of 35 days.
It emits low energy X-rays and electrons.
Every few weeks Davis bubbled helium gas throughout the tank and
forced it to circulate through an ionization detector where he
counted the number of $^{37}_{18}{\rm Ar}$ decays, extracting the number
of neutrino interactions that occurred.

Other famous radiochemical experiments with metallic Gallium
as a target were performed, using the neutrino capture
\be
\nu_{e} + ^{71}_{31}{\rm Ga} \ \rightarrow \ ^{71}_{32}{\rm Ge} + e \ .
\ee 
It has a much lower energy threshold (233~keV) than the
chlorine reaction, making it sensitive to nearly all the
solar neutrino spectrum. Three experiments, GALLEX and GNO,
at the Gran Sasso Underground Laboratory in Italy, and the
Soviet-American Gallium Experiment at the Baksan Neutrino
Observatory in the Caucasus mountains in Russia,
joined forces to measure the rate of $\nu_{e}$s arriving from
the Sun over the period from 1990 to 2006 \cite{gallium}.
They measured only 1/2 of the expected number, which turned
out to be also due to neutrino oscillations.

\begin{figure}
\center
\scalebox{0.3}{\includegraphics{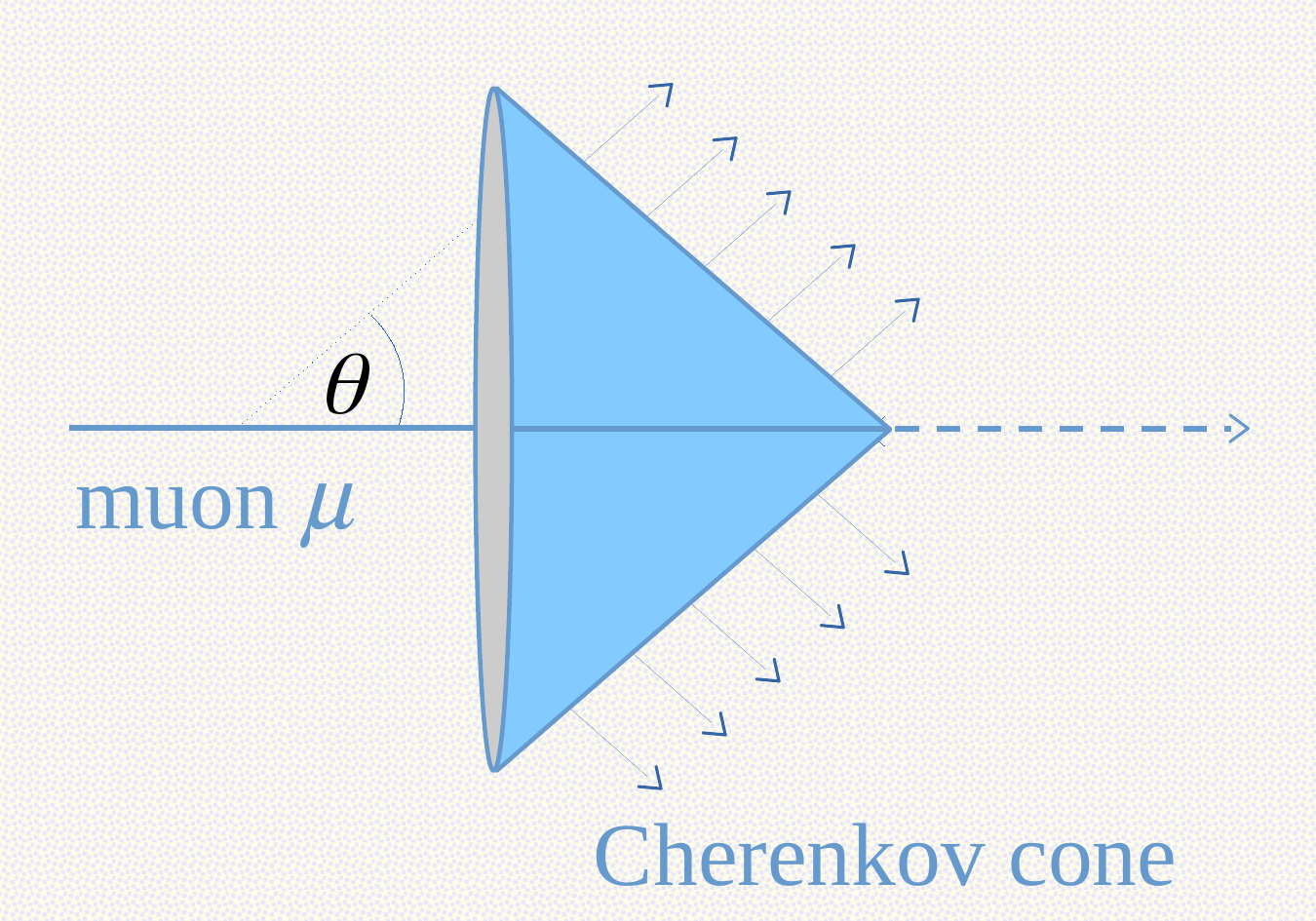}}
\caption{Illustration of the Cherenkov radiation, which occurs
when a particle -- in this example a muon -- inside a medium
exceeds the speed of light in this medium. The opening angle
$\theta$ indicates the speed of the particle.}
\label{figCherenkov}
\end{figure}

The Super-Kamiokande experiment (mentioned before in Section \ref{osci})
is one of the most iconic neutrino detectors in existence. It is
a 41~m height by 39~m diameter cylinder filled with purified
water and instrumented by more than 11,000 photo-multiplier
tubes to detect the Cherenkov radiation generated by electrons
recoiling from elastic scattering with the neutrinos 
\be
\nu_x +e \rightarrow \nu_x +e \ ,
\ee
$x \in \{ e,\mu,\tau\}$. Cherenkov radiation is emitted when a
charged particle propagates through a medium faster
than the speed of light in this medium. It forms a cone analogous
to the Mach cone produced by a supersonic jet breaking the sound
barrier in air, see Figure \ref{figCherenkov}.
The opening angle $\theta$ of the cone reveals the particle's
velocity. The projection of the Cherenkov cone onto the detector
walls is used to reconstruct the neutrino direction and energy.

The most powerful solar neutrinos are generated in a process
which involves the element $^{8}$B. This
detector was able to distinguish the interactions of $^8$B solar
neutrinos with energies above $\approx 5~{\rm MeV}$. It consistently
reported slightly less than 1/2 of the expected number of events coming
from the Sun; this also became part of the Solar Neutrino Puzzle.

In the SNO experiment (mentioned before) heavy water D$_2$O
enables the detection of the following reactions \cite{sno}:
\begin{eqnarray}
\nu_{e} + d & \rightarrow & p+p+e \hspace{8mm} {\rm (CC)} \ , \nn \\
\nu_{x} + d & \rightarrow & \nu_{x} + p + n \hspace*{6mm} {\rm (NC)}\ , \nn \\
\nu_{x} + e & \rightarrow & \nu_{x} + e \hspace{1.4cm}  {\rm (ES)} \ ,
\end{eqnarray}
where again $x \in \{ e, \mu, \tau\}$, the deuteron $d$ is composed
of a proton and a neutron, and ES means Elastic Scattering.
Being able to observe the NC reaction for all neutrino flavors, SNO
managed to measure the total neutrino flux of $^8$B-related
neutrinos coming from the Sun and to verify that it was consistent with
the Standard Solar Model. Furthermore, by observing the NC and
ES reactions, it was also able to confirm that $\nu_{e}$
were converting into other flavors due to matter-enhanced neutrino
oscillations before the neutrinos exit the Sun
(Mikheyev-Smirnov-Wolfenstein effect \cite{msw}).

Solar neutrinos can also be detected by the use of high-purity
scintillation detectors located at high depths such as Borexino
\cite{borexino}, a spherical volume of high purity liquid
scintillator capable of detecting the elastic scattering of
neutrinos off atomic electrons ($\nu_{e} +e \rightarrow \nu_{e} + e$)
down to energies of a few keV. Borexino is located in the Gran
Sasso Underground Laboratory in Italy, at 1400 m depth under
the Gran Sasso mountain. It improved our
understanding of the energy generation processes inside the Sun,
being able to detect neutrinos from all the nuclear reactions
occurring in the Sun's interior.

As mentioned before, another natural source of neutrinos is
the Earth's atmosphere, from where we receive a steady flux
averaging roughly 1 neutrino per cm$^2$ per second of energies
from 100 MeV to 1~TeV (1~TeV = $10^{12}$~eV). This is millions of
times smaller than the flux of higher energy solar neutrinos or
geo-neutrinos. Nonetheless it is readily detected by means of a CC
interaction with protons or neutrons instead of electrons, which
is 1 million times more probable as well. Atmospheric neutrinos
have been detected by Super-Kamiokande, see Section \ref{osci},
and by several other observatories.

Also available are focused neutrino beams from accelerator
facilities around the world, which can produce high intensity
pulsed beams of neutrinos with energies ranging from 1~GeV to
1~TeV, in some cases focused towards the detector direction.
These beams are produced by impacting accelerated high energy
protons onto material targets to generate short-lived particles
that produce neutrinos as one of their decay products. Short
pulses, ranging from a few hundred nanoseconds up to tens of
microseconds, can be generated depending on the accelerator facility.
Detections can be read out only at the moment when the beam is
expected to arrive, which is short enough to almost eliminate
cosmogenic activity occurring in coincidence with the short
pulses. This technique is, of course, not available for natural
sources like the Sun, the atmosphere or the Earth's interior,
which continuously emit neutrinos.

Recently, neutrinos with energies in the range of 3 to 52.8~MeV,
such as those produced in nuclear reactors, the Sun and some
accelerators have been detected through the channel known as
Coherent Elastic Neutrino-Nucleus Scattering  (called CEvNS).
In this scattering, $\nu + N \rightarrow \nu + N$,
a neutrino interacts coherently with all the nucleons of an
atomic nucleus as an entity. To this end,
their de Broglie wavelength must be larger than the
size of the nucleus, so they must have energies
below some 50~MeV for most nuclei. As a result, the
cross-section is increased by a factor roughly equal to the
square of the number of neutrons in the nucleus (the
proton contributions nearly cancel).

This large enhancement of the interaction probability opens the
possibility to use much lighter detectors. Its implementation
required the development of very sensitive detectors capable of
measuring the feeble recoil of a nucleus
depositing only a few hundred eV in the detector.
This is the same kind of sensitivity that has
been developed to try to detect (elusive) Dark Matter.
The process was predicted in 1974 \cite{freedman}, and it
was finally observed in 2017, with a small
scintillator detector of only 14.57~kg \cite{cevns1}.
Thanks to this new development, it is now conceivable to observe
neutrinos with much smaller detectors than previously thought possible.

Neutrinos from all these sources have been detected and studied
over the past 70 years. The detector designs vary accordingly
with the intensity of the source and the energy of the neutrinos
it produces.

\subsection{Detection of high-energy neutrinos}

The dominant mode of interaction of neutrinos with TeV energies and
above is deep inelastic scattering. In a CC interaction 
\be
\nu_{l} + N \rightarrow l^{-} + X \ ,
\ee
the disintegrated nucleus $N$ produces a cascade of particles $X$,
alongside the charged lepton $l^-$ ($e$, $\mu$ or $\tau$).
A NC interaction
\be
\nu_l+ N \rightarrow \nu_l + X
\ee
produces only a cascade (without $l^{-}$).
When the charged lepton or the cascade
particles move faster than the speed of light in the detection
medium, Cherenkov light is emitted. In neutrino telescopes such
as IceCube, neutrino interactions are identified by the detection
of Cherenkov light with a large UV component.
At these energies, the neutrino-nucleon cross-section
and the steeply falling neutrino flux combine to yield rates that
require a Giga-ton scale target mass, or km$^3$-scale volume of
water to be practical (minimum 1 event per day).

From 1993 to 1995, the DUMAND project (Deep Underwater
Muon And Neutrino Detector), championed by Frederick Reines and
John Learned, attempted to deploy photo-multiplier tubes in
strings at a depth of 4800 m off the coast of Hawaii, but
it was cancelled after a failed first attempt. However, it
laid the foundations for successful neutrino telescopes that
followed its path. These include the Baikal neutrino telescope
\cite{baikal} in a freshwater lake in Siberia, and the ANTARES
neutrino telescope \cite{antares} in the Mediterranean sea.

\section{IceCube}
\label{IceCube}

\begin{figure}
\center
\scalebox{1.6}{\includegraphics{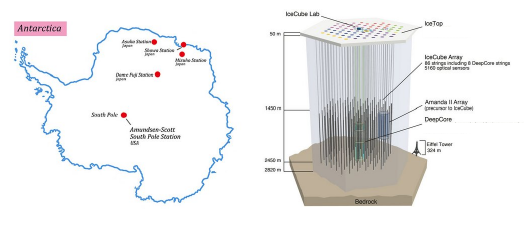}}
\caption{On the left: map of the Antarctica, indicating the South Pole
and the Amundsen-Scott Station. On the right:
schematic of the IceCube detector. (Source: Wikipedia)}
\label{fig:icecube}
\end{figure}

The IceCube observatory is located close to the South Pole, near the
Amundsen-Scott Station, see Figure \ref{fig:icecube} on the
left.\footnote{For further details, we refer to Ref.\ \cite{Nobel}.}
Strings of 60 Digital Optical Modules (DOMs), separated
every 17~m, are deployed over 1~km at depths between 1450~m and
2450~m below the surface of the ice. Each DOM comprises a 24.5
cm-diameter PMT with integrated digitizing electronics, and sends its
data to the surface via electric cables. A total of 86 strings were
deployed by hot water drilling in a hexagonal array and triangularly
spaced to one another by 125 m. This results in a volume of roughly
1~km$^3$ of ice, instrumented with over 5000 DOMs. A schematic illustration
of the detector is shown in Figure \ref{fig:icecube} on the right.

Below 2000~m, the ice is naturally devoid of bubbles, which favors
the propagation of the Cherenkov light (absorption length ~200 m).
The neutrino direction is determined from the relative arrival
times of the detected photons, while the deposited energy is
obtained from the total number of detected photons. IceCube
neutrino events are roughly divided into two main topologies:
\begin{itemize}
\item Tracks, elongated patterns of PMT hits across large portions
of the instrumented volume, and typically produced by CC interaction
of $\nu_{\mu}$s.
\item Cascades, roughly spherically-symmetric PMT-hit
patterns generated by CC interactions of $\nu_{e}$ or $\nu_{\tau}$,
or NC interactions of neutrinos of all flavors.
\end{itemize}
The neutrino direction of a track event at 100~TeV ($10^{14}$~eV)
can be reconstructed within 0.3$^\circ$ accuracy, while for
a cascade event of the same energy, the resolution is about $5^\circ$.

On the surface, an array of Cherenkov detectors (IceTop) is
installed to measure air showers from cosmic rays in the 300~TeV to
1~EeV energy range. This serves as a ``veto'' over a small solid
angle, {\it i.e.}\ such events must be rejected.

The detector was constructed between 2004 and 2011. Since then
it has observed the sky over 99\% of the time.

\subsection{Halzen's initiative}

Francis Halzen first presented the idea, which ultimately led to the
IceCube Observatory, at a conference in Poland in 1988.
In the proceedings contribution \cite{note1988}, he
and John Learned described the possibility of detecting
``the Cherenkov light of high energy muons traversing
  optically clear deep polar ice'', and outlined a strategy
to develop a neutrino telescope in Antarctic ice that was
both cost effective and attractive from the physics perspective.
The note ends with the sentence:

\vspace{0.3cm}
\begin{minipage}{0.85\columnwidth}
  ``{While the South Pole may not be as pleasant as Hawaii,
    or as convenient as Arkansas, or even Lake Baikal, it may
    turn out to be the best place to start high energy neutrino
    astrophysics.}''
\end{minipage}
\vspace{0.3cm}

\begin{figure}
\centering
\scalebox{1}{\includegraphics{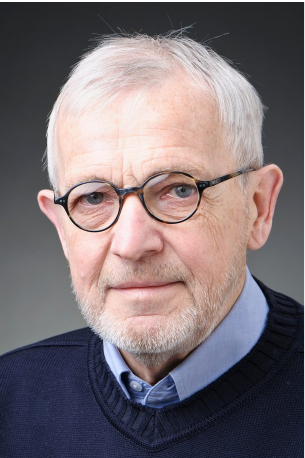}}
\vspace*{2mm}
\caption{Francis Halzen was Born in Tienen, Belgium in 1944.
He earned his PhD in  physics at the University of Leuven in 1969.
He was an associate scientist at CERN for two years, working in
the Theory Department. In 1972 he moved to the University of
Wisconsin-Madison where he has remained ever since.
\vspace*{2mm} \newline
Halzen is a theoretical physicist, originally interested in
accelerator-based particles. Still, since 2001 he has been
the Principal Investigator of IceCube. He commented his
unusual role as follows \cite{Thomas}:
``I always thought it was a bad idea -- I still think so -- to
have a theorist trying to lead an experiment. But actually, in
practice, it worked very well. At different stages, I tried to
get rid of this job and it never worked.''
\vspace*{2mm} \newline
Remarkably, this is the first time since 1992 that a physics
Nobel Prize is awarded to a single person, so Halzen receives
the full amount of 12 million Swedish kronor. Somewhat ironically,
he has never travelled to the Antarctic himself.}
\label{fig:halzen}
\end{figure}

Halzen was inspired by the Soviet RAMAND (Radio-wave Antarctic
Muon and Neutrino Detector) project, which had been developed at
the Vostok station in East Antarctica, in the period of 1985-1990
\cite{RAMAND}.
It wanted to use the Askaryan effect: high-energy neutrinos
(above $\approx 10^{14}$~eV) cause a cascade of charged particles,
which then emits short pulses of radio-frequency radiation.
The idea was to detect them by antennae at the surface of the ice.
From 1988 to 1990 a prototype was installed. The project of a
large-scale detector was cancelled in 1991, after the collapse of
the Soviet Union.

In the years after the note of 1988, Learned devoted his work to
the development of DUMAND, while Halzen developed the idea of using
Antarctic ice.
He became the Prime Investigator of the Antarctic Muon And Neutrino
Detection Array (AMANDA) \cite{amanda}.
In 1991, the deployment of a string was successfully tested
in the Greenland ice-sheet. It detected the Cherenkov light produced
by cosmic muons. Here, for the first time,
strings of PMTs were lowered into 1 km deep holes in the ice.
This work was guided by Bruce Koci, a leading expert in ice
drilling.
AMANDA was constructed between 1993 and 2000 and provided numerous
results, until it was decommissioned in 2009. Particularly
important was its measurement of atmospheric neutrinos with
energies in the range of 50~GeV to a few TeV \cite{amanda2},
which paved the way for the discovery of astrophysical neutrinos
by IceCube. The idea was again the detection of Cherenkov
radiation due to the emission of high-energy secondary
particles with electric charge.

\begin{figure}
\centering
\scalebox{0.07}{\includegraphics{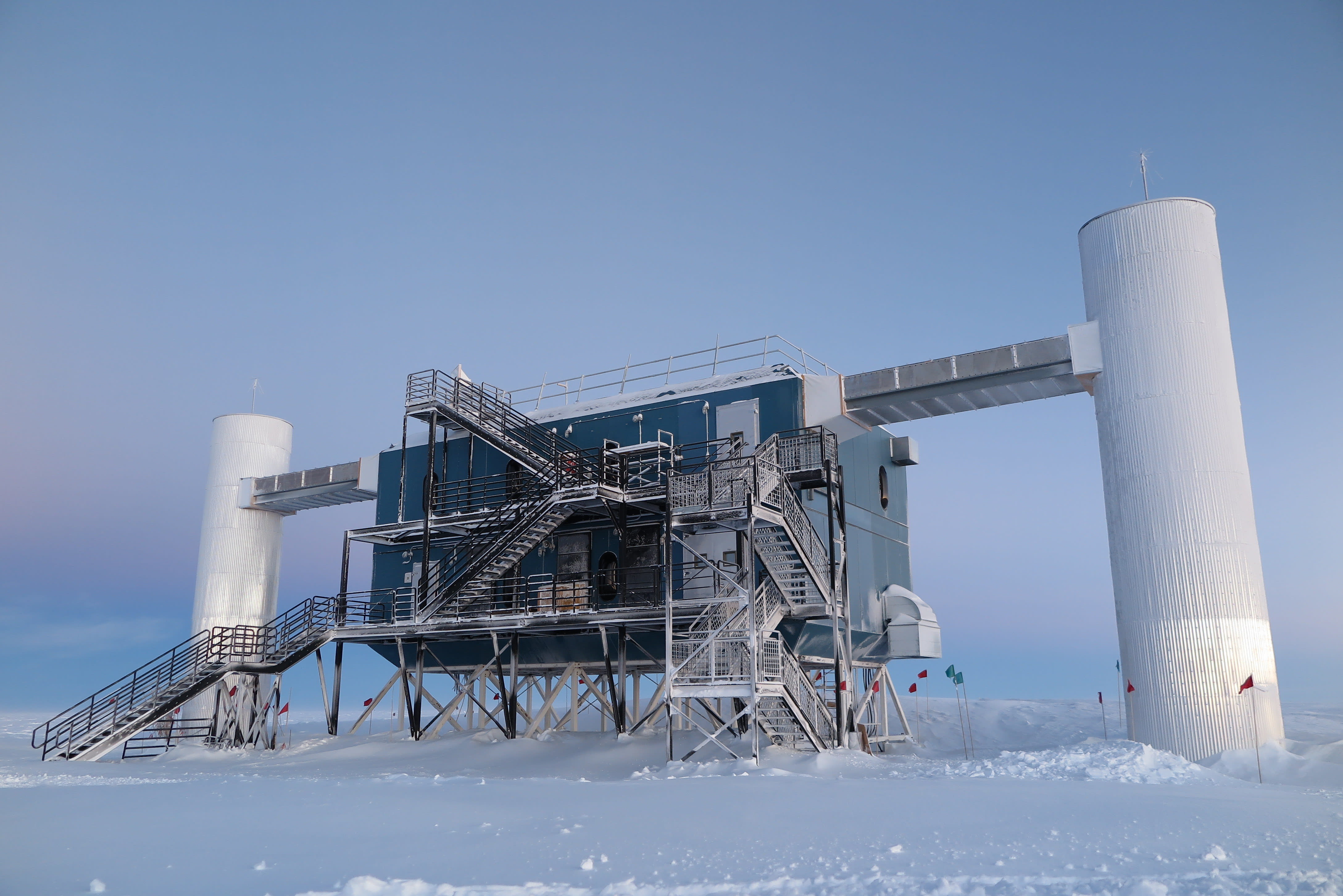}}
\caption{The IceCube Laboratory building houses systems of data
acquisition and communication --- it transmits interesting
data via satellite. The accommodations are not in
this building. (Credit to Sven Lidstr\"{o}m, IceCube/NSF)}
\label{IceCubeBuilding}
\end{figure}

\subsection{Discovery of high energy cosmic neutrinos}

\begin{figure}
\hspace{0.05cm}
\scalebox{1.6}{\includegraphics{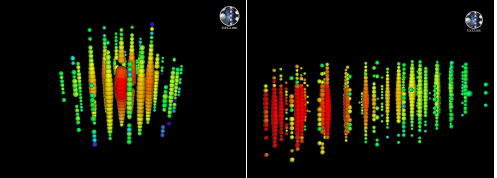}}
\caption{Two event displays of high-energy astrophysical
  neutrino events detected by IceCube. Left: ``Bert'' with
  1.04~PeV, possibly initiated by a $\nu_e$ or $\nu_{\tau}$.
  Right: A track event initiated by a $\nu_{\mu}$ with most
  probable energy of 466~TeV, interacting in the ice in or
  around IceCube. (Credit to IceCube Neutrino Observatory-Galleries)}
\label{fig:bert-ernie}
\end{figure}

IceCube began operations with its near total instrumented volume
in 2010 and was completed in 2011. Then, in 2013, two events
with very high energy were discovered while parsing through the
data: a 1.04~PeV ($10^{15}$eV) event occurring in August 2011,
nicknamed ``Bert'', and a 1.14~PeV event in January of
2012, nicknamed ``Ernie'' (both referring to Sesame Street
characters), see Figure \ref{fig:bert-ernie}. These were
the first evidence of neutrinos of astrophysical origin ever
recorded. Bert and Ernie served to define a strategy to systematically
search for more outliers like them in the data, which yielded
28 events in the energy range between 30~TeV to 1.14~PeV. A
statistical analysis \cite{discovery} rejected the hypothesis
that these events were produced in the atmosphere with a
 $5.7\sigma$ significance, surpassing the $5\sigma$ convention
for a scientific discovery in particle physics. Astrophysical
neutrinos had officially been discovered! 

The most recent update on the astrophysical neutrino analysis
of IceCube was published earlier this year \cite{ic2026}. It
includes the highest energy neutrino ever recorded at 11.4~PeV.
The results and their interpretation have been consistent
throughout the years: the Earth is bathed by an
isotropic diffuse flux of astrophysical neutrinos, with an
equal composition of all three flavors, produced mainly outside
our Milky Way galaxy. High energy neutrinos produced inside
our galaxy have also been identified.
They appear to come from all directions as well, not from
specific objects, and at a much lower rate.
These neutrinos seem to be created when cosmic rays
(protons and nuclei) are accelerated within the galaxy and
interact with the interstellar gas.

What about the origin of the extragalactic high-energy
neutrinos? Based on IceCube observations, it is now believed
that they are produced in connection to Active Galactic
Nuclei (AGN). These are very bright central regions of
certain galaxies where a rotating supermassive black hole
swallows material causing the outflow of a collimated jet of
relativistic material. When the jet points towards the
Earth, the object is called a ``blazar''. On September
22, 2017, IceCube detected a 290~TeV $\nu_{\mu}$ which
pointed, within 0.06$^\circ$, to the location of the blazar
TXS-0506+056 \cite{blazar}, a well known source of high-energy
$\gamma$-rays which had been ``flaring'' in previous months. Following
this detection, IceCube alerted observatories worldwide to do
follow-up observations, registering the activity of the blazar
in several wavelengths. This occurrence marks the birth of
multi-messenger astronomy, where astrophysical events can
be studied using photons of various wavelengths, neutrinos,
and potentially gravitational waves as well.

There are also strong indications from IceCube that the AGN
of the galaxy known as Messier-77 is a high-energy
neutrino source. For other objects, however, such as
Gamma-Ray Bursts, expected to be further sources of
these type of neutrinos, IceCube has not yet found correlations.

\begin{figure}
\vspace*{-5mm}
\centering
\scalebox{0.35}{\includegraphics{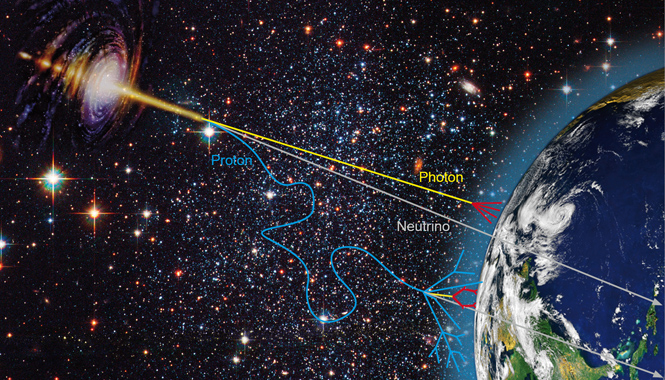}}
\caption{Symbolic illustration of different astroparticles
trajectories: electrically charged particles or nuclei are deflected
by galactic and intergalactic magnetic fields, whereas photons and
neutrinos follow
the geodesics, so one has a chance to trace back their origin.}
\label{fig:Astroparticles}
\end{figure}

\subsection{Towards a cosmic map}

IceCube-Gen2 \cite{icgen2} is the proposed upgrade of IceCube
to an 8~Gton mass of Antarctic ice. It is expected to take
8 years to construct and to begin operations in the early
2030s. It will increase the rate of observed neutrinos by
a factor of ten, enabling the detection of sources 5 times fainter
than IceCube. It will also feature an array of radio detectors
that will extend the energy range to the EeV ($10^{18}$ eV)
level, evoking the concept of the early Soviet RAMAND
project \cite{RAMAND}. This is supposed to open a new window
into the extremely high energy
Universe. It is expected to mark the beginning of a new era
for multi-messenger astronomy, aiming to map the neutrino sky
in details that have never been seen before.

Other projects that will continue to monitor the neutrino sky
in the coming years include the ANTARES \cite{antares},
Baikal-GVD \cite{BaikalGVD}, KM3Net \cite{km3net}, P-ONE
\cite{pone}, and TRIDENT \cite{Trident}
neutrino telescopes. This network of observatories, linked to
the wealth of optical, radio, X-ray, $\gamma$-ray, cosmic ray,
and gravitational wave observatories, 
will hopefully enhance our understanding
of the Universe in ways that we are only beginning to grasp.

\section{Epilogue}
\label{epi}

Although we have never met Francis Halzen, we would like to
end with a personal recollection by one of us (WB). In 1985, after
two years of studies at ETH Zurich, I had the chance to spend
three months at CERN as a {\it summer student}. I was assigned to
a neutrino experiment which was under construction, its name
was CHARM II (for CERN-Hamburg-Amsterdam-Rome-Moscow), and
the goal was a precision study of the scattering of $\nu_{\mu}$
and $\bar \nu_{\mu}$ on electrons.

It was my task to develop an alarm system in case that any
of the numerous cables was missing voltage. I was told that this
was very important for the experiment, which was probably an
illusion, but I learned that it is important to motivate the students.

I had not yet heard any lectures on particle physics.
In order to have
an idea what this experiment was about, I studied by myself a
textbook, which was new at that time. It helped and excited
me a lot, it explains the theory with an orientation close to
particle-phenomenology, and I highly recommend it even today;
the authors are Francis Halzen
and Alan D.\ Martin \cite{QuarksLeptons}.

\ \\
\noindent
{\bf Acknowledgements:} 
This work was supported by UNAM-DGAPA through the projects PAPIIT IG100826
and IN104026, and by the {\it Secretar\'{\i}a de Ciencia, Humanidades,
Tecnolog\'{\i}a e Innovaci\'{o}n de M\'{e}xico} (SECIHTI),
project CF-2023-I-1169.

\end{document}